\documentclass[reprint,amsmath,amssymb]{revtex4-2}

\usepackage{graphicx}
\usepackage{dcolumn}
\usepackage{bm}

\usepackage[utf8]{inputenc}
\usepackage[T1]{fontenc}
\usepackage{mathptmx}

\begin{document}
\title{Renormalization of F\"{o}rster radius in inhomogeneous environment}
\author{L. S. Petrosyan  and T. V. Shahbazyan} 
\affiliation{Department of Physics, Jackson State University, Jackson, MS 39217 USA}


\begin{abstract} 
We study F\"{o}rster resonance energy transfer (FRET) between a donor and an acceptor placed in an inhomogeneous environment characterized by a complex dielectric function, e.g., near a metal-dielectric interface. we show that, in the absence of plasmonic enhancement effects, the F\"{o}rster radius, which defines the characteristic distance for efficient FRET, is reduced due to a competing energy transfer (ET) channel to the environment. 

\end{abstract}

\maketitle



\section{Introduction}

F\"{o}rster resonance energy transfer\cite{forster-ap48,dexter-jcp53}  (FRET)  between spatially separated donor and acceptor fluorophores, e.g., dye molecules or semiconductor quantum dots, underpins diverse phenomena  such as photosynthesis, exciton transfer in molecular aggregates, or interaction between proteins.\cite{andrews-book,ag-book,lakowicz-book}  FRET spectroscopy has been widely used in numerous applications, e.g.,  in studies of protein folding \cite{deniz-pnas00,lipman-science03}, live cell protein localization \cite{selvin-naturesb00,sekar-jcb03}, optical sensing \cite{gonzalez-bj95,medintz-naturemat03} and light harvesting \cite{andrews-lp11}. During the past two decades, significant progress was made in the enhancement and control of energy transfer (ET) by placing fluorophores in microcavities \cite{hopmeier-prl99,andrew-science00,finlayson-cpl01} or near metal-dielectric structures supporting plasmon resonances \cite{leitner-cpl88,lakowicz-jf03,andrew-science04,lakowicz-jpcc07-1,lakowicz-jpcc07-2,krenn-nl08,rogach-apl08,bodreau-nl09,yang-oe09,an-oe10,lunz-nl11,zhao-jpcc12,west-jpcc12,lunz-jpcc12}. While direct FRET due to dipole coupling between the fluorophores is  efficient for donor-acceptor separations below the  F\"{o}rster radius $R_{F}$ ($2\div 10$ nm for dye molecules) \cite{lakowicz-book}, the plasmon-mediated ET channels  provided by metal nanoparticles \cite{nitzan-cpl84,nitzan-jcp85,druger-jcp87,dung-pra02,stockman-njp08,pustovit-prb11,pustovit-prb13,schatz-jpcl17},  films and waveguides \cite{dung-pra02,moreno-nl10}, or charge-doped monolayer graphene \cite{velizhanin-prb12} can significantly enhance FRET  at a much longer distances.

At the same time, the quantum efficiency of a single fluorophore situated near a metal-dielectric structure is determined by the interplay between plasmonic enhancement and dissipation in metal \cite{feldmann-nl05,novotny-prl06,sandoghdar-prl06,halas-nl07}, which depends  sensitively on fluorophore's proximity to the metal \cite{nitzan-jcp81,ruppin-jcp82}. In a similar way, the plasmonic enhancement of FRET between a donor and an acceptor is offset by dissipation of  excited donor's energy if its distance to the metal is sufficiently small \cite{pustovit-prb11}. In the \textit{absence} of plasmon resonances, single-molecule fluorescence in inhomogeneous and absorptive environments, e.g., near a metallic interface, is suppressed if the ET rate to the environment exceeds the radiation rate \cite{silbey-review}. A similar effect is also expected for FRET  between donor and acceptor molecules in the presence of a competing ET process.

In this paper, we present an analytical model, supported by numerical calculations, for FRET between the molecules in inhomogeneous and absorptive environments, e.g., near a metal interface, in the \textit{absence} of plasmonic enhancement effects. By extending the standard derivation of FRET rate to include an additional ET channel, we show that the effect of environment is to reduce the original  F\"{o}rster radius $R_{F}$ by the factor $\sim (Q_{d}/q_{d})^{1/6}$, where $Q_{d}$ is donor's quantum efficiency in an  inhomogeneous environment and $q_{d}$ is its intrinsic quantum yield.

\section{FRET probability and F\"{o}rster radius}

We start with recalling the standard approach to FRET from an excited donor situated at $\bm{r}_{d}$ characterized by dipole moment  $\bm{p}_{d}=p_{d}\bm{n}_{d}$ ($\bm{n}_{d}$ is the dipole orientation) and free space fluorescence rate $\gamma_{d}= \gamma_{d}^{r}+\gamma_{d}^{nr}$  that is comprised of radiative ($\gamma_{d}^{r}$) and non-ratiative ($\gamma_{d}^{nr}$)  rates. The radiative decay rate is $\gamma_{d}^{r}=(4 \omega^{3}/3\hbar c^{3})|\bm{p}_{d}|^{2}$, where $\omega$ is the emission frequency and $c$ is the speed of light, while  $q_{d}=\gamma_{d}^{r}/\gamma_{d}$ is  donor's intrinsic quantum efficiency. The F\"{o}rster ET represents  excitation of an acceptor  by the donor's  electric field $\bm{E}_{d}(\bm{r}_{a})$ at  the acceptor's position $\bm{r}_{a}$.  Within the standard approach, in the first order, the  probability rate of such a process has the form \cite{ag-book}
\begin{equation}
W_{a}=\frac{2\pi}{\hbar}|\bm{p}_{a}\cdot \bm{E}_{d}(\bm{r}_{a})|^{2}f_{a}(\omega),
\end{equation}
where $\bm{p}_{a}=p_{a}\bm{n}_{a}$ is acceptor's dipole moment and $f_{a}(\omega)$ is its normalized spectral function.  Using the relation between the spectral function and  the absorption cross section $\sigma_{a}(\omega)=(4\pi^{2}p_{a}^{2}\omega/3c)f_{a}(\omega)$, the FRET probability rate takes the form
\begin{equation}
\label{prob-rate}
W_{a}=\frac{3c}{2\pi\hbar\omega}\left |\bm{n}_{a}\cdot \bm{E}_{d}(\bm{r}_{a})\right |^{2}\sigma_{a}(\omega).
\end{equation}

In the \textit{absence} of an inhomogeneous environment, the electric field at the acceptor's position has the form $\bm{E}_{d}(\bm{r}_{a})=\bm{D}^{0}(\bm{r}_{a},\bm{r}_{d})\bm{p}_{d}$, where $\bm{D}^{0}(\bm{r}_{a},\bm{r}_{d})$ is the free-space electromagnetic (EM) Green function dyadic. For close donor-acceptor separations, the Green function is approximated by its near-field limit, describing dipole-dipole coupling, and the transition matrix element takes the form $\left |\bm{n}_{a}\cdot \bm{E}_{d}(\bm{r}_{a})\right |^{2}=|D_{ad}^{0}|^{2}\left |p_{d}\right |^{2}$, where $D_{ad}^{0}=\kappa_{ad}/ r_{ad}^{3}$. Here, $r_{ad}$  is the donor-acceptor  distance  and $\kappa_{ad}$  describes their dipoles' mutual orientation ($\kappa_{ad}^{2}=2/3$ for random orientations). In this case, the FRET probability rate (\ref{prob-rate}) takes the  form 
\begin{equation}
\label{prob-rate-free}
W_{a}(r_{ad})=\frac{3c\kappa_{ad}^{2}}{2\pi\hbar\omega r_{ad}^{6}}\sigma_{a}(\omega)\left |p_{d}\right |^{2}.
\end{equation}
The F\"{o}rster radius $R_{F}$ is the characteristic distance defined by the condition \cite{ag-book} $\tau_{d}W_{a}(R_{F}) = 1$, where $\tau_{d}=\gamma_{d}^{-1}$ is isolated donor's fluorescence time, implying that, during time $\tau_{d}$,  the same amount of energy is transferred from a donor to the acceptor situated at a distance $R_{F}$ as it is lost by an isolated donor to free-space fluorescence. For a donor with large spectral linewidth, this condition should be frequency-integrated with donor's normalized spectral function $f_{d}(\omega)$. Using the relation $\tau_{d}=q_{d}/\gamma_{d}^{r}=3q_{d}\hbar c^{3}/4|p_{d}|^{2}\omega^{3}$, we obtain the standard expression for the F\"{o}rster radius \cite{ag-book}
\begin{equation}
\label{radius-forster}
R_{F}^{6}= \frac{9c^{4}q_{d}\kappa_{ad}^{2}}{8\pi }\int\frac{d\omega}{\omega^{4}}f_{d}(\omega)\sigma_{a}(\omega).
\end{equation}
Accordingly, the normalized FRET rate $\gamma_{ad}$ takes the form 
\begin{equation}
\label{rate-forster-free}
\frac{\gamma_{ad}}{\gamma_{d}}=\left (\dfrac{R_{F}}{r_{ad}}\right )^{6},
\end{equation}
implying that,  for $r_{ad}<R_{F}$, FRET is the donor's dominant  energy loss channel. 

\section{FRET in inhomogeneous environment}

If donor and acceptor are placed in an inhomogeneous absorptive environment, e.g., near a metal-dielectric structure, an additional ET channel opens up for an excited donor which competes with the donor-acceptor ET and radiation. To incorporate the effect of the environment, we adopt semiclassical approach and present the \textit{time-dependent} donor's electric field $\tilde{\bm{E}}_{d}(t,\bm{r}_{a})$ at the acceptor's position as
\begin{equation}
\label{electric-time}
\tilde{\bm{E}}_{d}(t,\bm{r}_{a})=\int dt' \tilde{\bm{D}}(t-t',\bm{r}_{a},\bm{r}_{d})\tilde{\bm{p}}_{d}(t'),
\end{equation}
where $\tilde{\bm{D}}(t-t',\bm{r}_{a},\bm{r}_{d})$ is time-dependent EM Green dyadic in the presence of the environment and $\tilde{\bm{p}}_{d}(t)=\bm{\mu}_{d}\rho_{d}(t)$ is time-dependent dipole moment. Here, $\rho_{d}(t)$ is donor's polarization that  satisfies the standard Maxwell-Bloch equation 
%
\begin{equation}
i\partial\rho_{d}/\partial t=(\omega-i\gamma/2)\rho_{d}
\end{equation}
with the initial condition $\rho(0)=1$, where $\gamma=\gamma_{d}+\gamma_{\rm et}$ is the donor's decay rate that includes  ET rate $\gamma_{\rm et}$ to the environment. For $\omega/\gamma\gg 1$ we can adopt adiabatic approximation to separate out fast (optical period) and slow (decay times)  processes. Presenting $\tilde{\bm{p}}_{d}(t)=e^{-i\omega t}\bm{p}_{d}(t)$, where $\bm{p}_{d}(t)=\bm{p}_{d}e^{-\gamma t/2}$ is  dipole moment's slow-varying envelope, and similarly $\tilde{\bm{E}}_{d}(t,\bm{r}_{a})=e^{-i\omega t}\bm{E}_{d}(t,\bm{r}_{a})$, we obtain, in adiabatic approximation, the  slow-varying envelope of donor's electric field as 
\begin{equation}
\label{electric-slow}
\bm{E}_{d}(t,\bm{r}_{a})=\bm{D}(\omega,\bm{r}_{a},\bm{r}_{d})\bm{p}_{d}(t),
\end{equation}
where frequency-dependent EM Green dyadic $\bm{D}(\omega,\bm{r}_{a},\bm{r}_{d})=\bm{D}^{0}(\bm{r}_{a},\bm{r}_{d})+\bm{D}^{\rm en}(\omega,\bm{r}_{a},\bm{r}_{d})$ includes the environment contribution $\bm{D}^{\rm en}(\omega,\bm{r}_{a},\bm{r}_{d})$. The latter defines the donor's ET rate to the environment as
\begin{equation}
\gamma_{\rm et}(\omega)=\frac{2}{\hbar}\,\text{Im} \left [\bm{p}_{d}\bm{D}^{\rm en}(\omega,\bm{r}_{d},\bm{r}_{d})\bm{p}_{d}\right ],
\end{equation}
which depends on the donor's emission frequency. Using Eq.~(\ref{electric-slow}) in Eq.~(\ref{prob-rate}), we obtain  probability rate that slowly, compared with optical period, evolves with time as
\begin{equation}
\label{prob-rate-gen}
W_{a}(t)=\frac{3c}{2\pi\hbar\omega}\left |D_{ad}(\omega)\right |^{2}\sigma_{a}(\omega)|p_{d}(t)|^{2},
\end{equation}
where $D_{ad}(\omega)=\bm{n}_{a} \bm{D}(\omega,\bm{r}_{a},\bm{r}_{d})\bm{n}_{d}=D_{ad}^{0}+D_{ad}^{\rm en}(\omega)$ is the donor-acceptor coupling and $D_{ad}^{\rm en}(\omega)$ describes the environment contribution to it.
Note that the absorption spectral band, which is determined by molecule's vibrational modes, is typically much larger than its decay rates and, hence, the acceptor's absorption cross section is not significantly affected by the environment.

In the presence of an inhomogeneous and absorptive environment, the  F\"{o}rster radius should be modified as the probability rate (\ref{prob-rate-gen})  evolves with  time following  $ |p_{d}(t)|^{2}=|p_{d}|^{2}e^{-\gamma t}$. Importantly, since $\gamma >\gamma_{d}$, the probability rate $W_{a}(t)$ can change substantially during time $\tau_{d}$. Therefore, when compared to  $\gamma_{d}$, the time dependent probability rate $W_{a}(t)$ should be replaced with its \textit{time-averaged} value
\begin{equation}
\label{prob-rate-aver}
\bar{W_{a}}=\frac{1}{\tau_{d}}\int_{0}^{\infty} \! dt\,  W_{a}(t)=\frac{\gamma_{d}}{\gamma}\, \frac{3c}{2\pi\hbar\omega}\left |D_{ad}(\omega)\right |^{2}\sigma_{a}(\omega)|p_{d}|^{2},
\end{equation}
where the factor $\gamma_{d}/\gamma$ characterizes a \textit{reduction} in the average FRET probability rate due to a competing ET channel to the environment. Normalizing Eq.~(\ref{prob-rate-aver}) by  $\gamma_{d}$ and integrating the result with normalized spectral function $f_{d}(\omega)$, we obtain the  \textit{modified} FRET rate $\bar{\gamma}_{ad}$ as
\begin{equation}
\label{fret-rate-env}
\frac{\bar{\gamma}_{ad}}{\gamma_{d}}=\frac{9c^{4}}{8\pi }\int\frac{d\omega}{\omega^{4}}\,Q_{d}(\omega)\left |D_{ad}(\omega)\right |^{2}f_{d}(\omega)\sigma_{a}(\omega),
\end{equation}
where 
%
\begin{equation}
Q_{d}(\omega)=\frac{q_{d}\gamma_{d}}{\gamma}=\frac{\gamma_{d}^{r}(\omega)}{\gamma_{d}+\gamma_{\rm et}(\omega)}
\end{equation}
is the quantum efficiency of an isolated donor in an absorptive environment. 

The effect of environment on the FRET rate (\ref{fret-rate-env}) is \textit{twofold}. First, the appearance of quantum efficiency $Q_{d}(\omega)$ in Eq.~(\ref{fret-rate-env}) results in a \textit{reduction} of the FRET rate at the same donor-acceptor distance $r_{ad}$ due to a competing ET channel to the environment. Second, the environment-mediated donor-acceptor coupling $D_{ad}^{\rm en}(\omega)$ can lead to strong \textit{enhancement} of FRET  if the donor-acceptor  pair is  situated near a plasmonic structure and their spectral overlap lies within the plasmon frequency band. In this case, the overall effect depends on the system geometry while being highly sensitive to the fluorophores' positions relative to plasmonic hot spots.\cite{pustovit-prb11}

\subsection{FRET in non-plasmonic absorptive environment}

In the rest of this paper, we focus on FRET between fluorophores in an absorptive environment but with \textit{no} plasmonic enhancement in the relevant frequency range. We are interested in the case when a donor and an acceptor are sufficiently close to each other so that the transition matrix element $D_{ad}(\omega)$ in Eq.~(\ref{fret-rate-env}) is dominated by the direct dipole coupling. In this case, as we show in the supplemental material, we can disregard the environment-mediated coupling $D_{ad}^{\rm en}$ and only include $D_{ad}^{0}=\kappa_{ad}/ r_{ad}^{3}$ in our further analysis. Note that, since the direct dipole coupling is instantaneous, then, for $\bm{D}(\omega,\bm{r}_{a},\bm{r}_{d})\approx \bm{D}^{0}(\bm{r}_{a},\bm{r}_{d})$, Eq.~(\ref{electric-slow}) is valid even \textit{without} adiabatic approximation. 

%
\begin{figure}[tb]
\vspace{2mm}
\centering
\includegraphics[width=0.90\columnwidth]{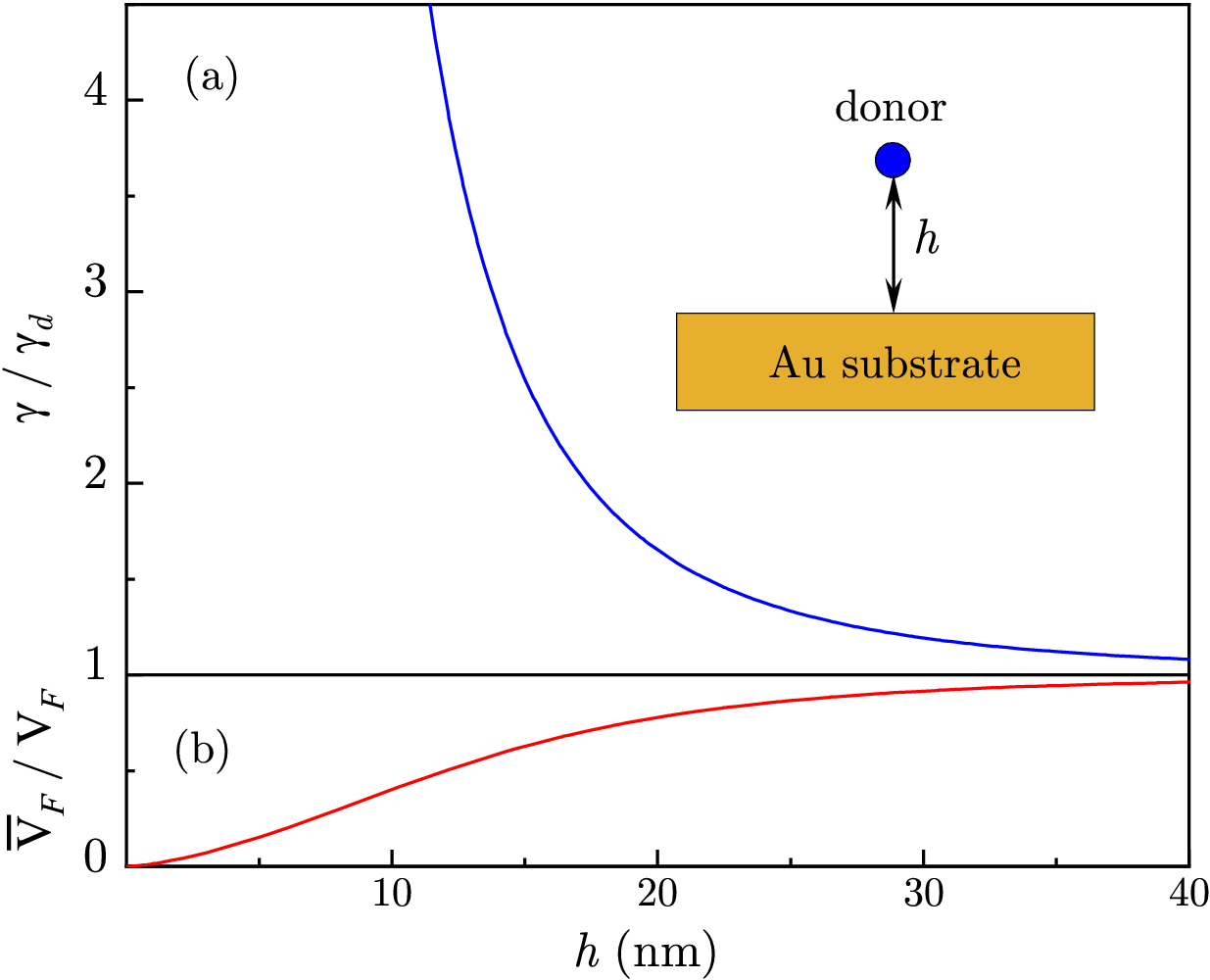}
%
\caption{\label{fig1} The normalized donor decay rate (a) and modified  F\"{o}rster volume (b) are plotted against donor's distance to a planar Au surface.
 }
\vspace{-4mm}
\end{figure}
%

In the absence of plasmon resonances and for a sufficiently narrow donor-acceptor spectral overlap, we can take the quantum efficiency out of frequency integral in Eq.~(\ref{fret-rate-env}) at a central overlap frequency $\omega_{\rm o}$ as $Q_{d}\equiv Q_{d}(\omega_{\rm o})$ to obtain 
\begin{equation}
\label{fret-rate-env-direct}
\frac{\bar{\gamma}_{ad}}{\gamma_{d}}=\frac{9c^{4}Q_{d} \kappa_{ad}^{2}}{8\pi r_{ad}^{6}}\int\frac{d\omega}{\omega^{4}}\,f_{d}(\omega)\sigma_{a}(\omega).
\end{equation}
Finally, after comparing Eq.~(\ref{fret-rate-env-direct}) to Eqs.~(\ref{radius-forster}) and (\ref{rate-forster-free}), the modified FRET rate can be presented as
\begin{equation}
\label{rate-forster-metal}
\frac{\bar{\gamma}_{ad}}{\gamma_{d}}=\left (\dfrac{\bar{R}_{F}}{r_{ad}}\right )^{6},
\end{equation}
where $\bar{R}_{F}$ is the \textit{modified} F\"{o}rster radius defined as
\begin{equation}
\label{forster-ratio}
\bar{R}_{F}^{6}=\frac{Q_{d}}{q_{d}}\,R_{F}^{6} =\frac{\gamma_{d}}{\gamma}\,R_{F}^{6}.
\end{equation}
The reduction in F\"{o}rster radius implies that, in the presence of an absorptive environment, a donor should be situated closer to an acceptor in order to transfer to it, during time $\tau_{d}$,  the same  amount of energy that is lost to free-space fluorescence.  

The F\"{o}rster radius characterizes the typical donor-acceptor distance at which, in the absence of inhomogeneous environment, the ET between them becomes efficient. Therefore, the minimum acceptor concentration for efficient FRET is at least one acceptor within F\"{o}rster's volume $V_{F}=4\pi R_{F}^{3}/3$. In the presence of inhomogeneous environment, the latter should be replaced my \textit{effective}  F\"{o}rster's volume $\bar{V}_{F}=4\pi \bar{R}_{F}^{3}/3$, which using Eq.~(\ref{forster-ratio}), is related to $V_{F}$ as
\begin{equation}
\label{forster-volume-mod}
\bar{V}_{F}=V_{F}\sqrt{\frac{\gamma_{d}}{\gamma}},
\end{equation}
where the last factor describes the \textit{shrinkage} of effective F\"{o}rster's volume as the full decay rate $\gamma=\gamma_{d}+\gamma_{\rm et}$ increases.

In Fig.~\ref{fig1}, we plot the  individual donor's decay rate $\gamma=\gamma_{d}+\gamma_{\rm et}$ and the modified F\"{o}rster volume $\bar{V}_{F}$ for a donor situated at a distance $h$ above the metal interface. With decreasing $h$, the decay rate $\gamma$ sharply increases as the ET rate  behaves as $\gamma_{\rm et} \propto h^{-3}$ close to the interface \cite{silbey-review}. In contrast, the modified F\"{o}rster volume $\bar{V}_{F}$ decreases according to Eq.~(\ref{forster-volume-mod}) and, correspondingly,  behaves as $\bar{V}_{F}\propto h^{3/2}$ close to the metal interface.

\section{conclusions}

In summary, we have developed an analytical model, supported by numerical calculations, for  F\"{o}rster resonance energy transfer (FRET) between a donor and an acceptor placed in inhomogeneous and absorptive environment, e.g., near a metal-dielectric structure. By extending the standard approach to FRET to include the additional energy transfer (ET) channel, we found that, in the absence of plasmon resonances, the F\"{o}rster radius can be significantly reduced due to a competing ET process from a donor to the environment. 

\acknowledgments
This work was supported in part by DOE/NNSA grant DE-NA0004218, NSF-DMR grant DMR-2302088, NSF-DMR grant 2301350, and NSF-PREM grant 2423854.


\end{document}